\documentclass[aps,pra,reprint,superscriptaddress,longbibliography,floatfix]{revtex4-2}
\usepackage[T1]{fontenc}
\usepackage[utf8]{inputenc}
\usepackage{lmodern}
\input{t1lmr.fd}
\DeclareFontShape{T1}{lmr}{bx}{sc}{<->ssub * cmr/bx/sc}{}
\usepackage{amsmath,amssymb,bm}
\usepackage{graphicx}
\usepackage{subcaption}
\usepackage{xcolor}
\usepackage{needspace}
\usepackage[colorlinks=true,linkcolor=blue!50!black,citecolor=blue!50!black,urlcolor=blue!50!black]{hyperref}

\begin{document}
\title{High-speed digital holography reveals propagating Doppler patterns on human skin}
\author{Zacharie Auray}
\affiliation{Institut Langevin, CNRS, ESPCI Paris, PSL University, Paris, France}
\author{Yann Fischer}
\affiliation{Institut Langevin, CNRS, ESPCI Paris, PSL University, Paris, France}
\author{Maxime Boy-Arnould}
\affiliation{Institut Langevin, CNRS, ESPCI Paris, PSL University, Paris, France}
\author{L\'eo Puyo}
\affiliation{Institut Langevin, CNRS, ESPCI Paris, PSL University, Paris, France}
\author{Guilhem Baechler}
\affiliation{Institut Langevin, CNRS, ESPCI Paris, PSL University, Paris, France}
\author{Basile Malbois}
\affiliation{Institut Langevin, CNRS, ESPCI Paris, PSL University, Paris, France}
\author{Jules Guillou}
\affiliation{EPITA Research Laboratory, Le Kremlin-Bic\^{e}tre, France}
\author{Adrien Gordon}
\affiliation{Institut Langevin, CNRS, ESPCI Paris, PSL University, Paris, France}
\author{Michael Atlan}
\affiliation{Tenon Hospital, Department of Plastic, Reconstructive and Aesthetic Surgery, Assistance Publique-H\^opitaux de Paris, Sorbonne Universit\'e, Paris, France}
\author{Michael Atlan}
\affiliation{Institut Langevin, CNRS, ESPCI Paris, PSL University, Paris, France}
\affiliation{EPITA Research Laboratory, Le Kremlin-Bic\^{e}tre, France}
\date{\today}
\begin{abstract}
Ultrahigh-speed digital holography reveals sharply delineated, propagating dark ridges on human periocular skin, a few millimetres thick under the reported imaging conditions. Interferograms acquired at approximately 16,000 frames/s were analyzed in 32-frame windows with a stride of 16 frames. Directional laser Doppler holography (LDH) composites encode positive and negative zeroth spectral moments in red and blue, respectively. Recordings of three volunteers including eyelid opening reveal curved fronts with opposite Doppler spectral asymmetries on either side, compatible with Rayleigh-type surface motion or more complex superpositions of mechanical waves. Dark ridges may result from low-frequency signal rejection near projected-velocity nodes or from attenuation of broadened Doppler spectra during rapid tissue motion and deformation. The maximum visually estimated apparent ridge speed is approximately 5~m/s and need not correspond to a mechanical-wave velocity. Repeated brief pencil-tip contacts in Volunteer~3 systematically produced a localized dark fringe centered on the contact point. These observations motivate wave-based and deformation-sensitive optical elastography.
\end{abstract}
\maketitle

\begin{figure}[t]
\centering
\begin{subfigure}[t]{0.48\columnwidth}
  \centering
  \includegraphics[width=\linewidth]{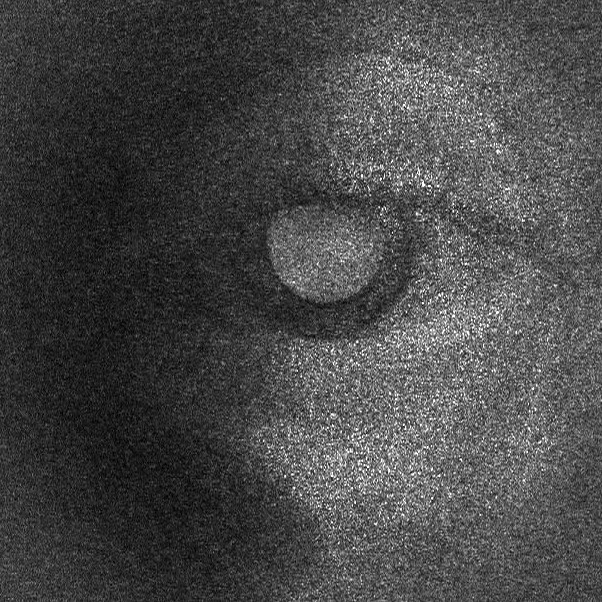}
  \caption{$M_0^+$}\label{fig:composite-m0plus}
\end{subfigure}\hfill
\begin{subfigure}[t]{0.48\columnwidth}
  \centering
  \includegraphics[width=\linewidth]{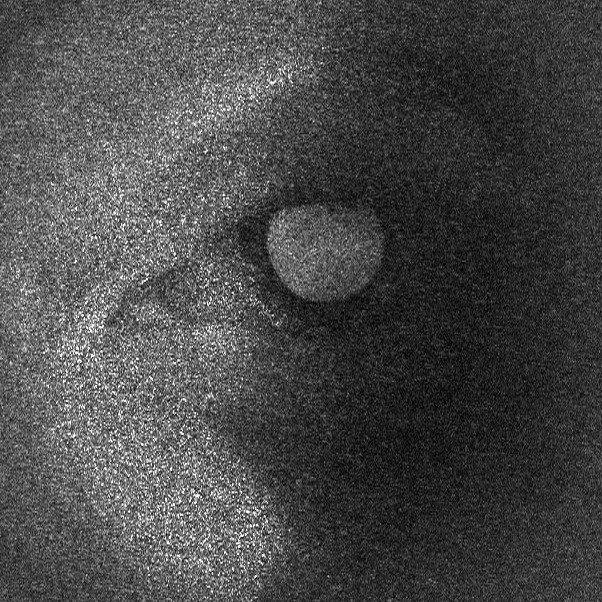}
  \caption{$M_0^-$}\label{fig:composite-m0minus}
\end{subfigure}
\par\smallskip
\begin{subfigure}[t]{\columnwidth}
  \centering
  \includegraphics[width=\linewidth]{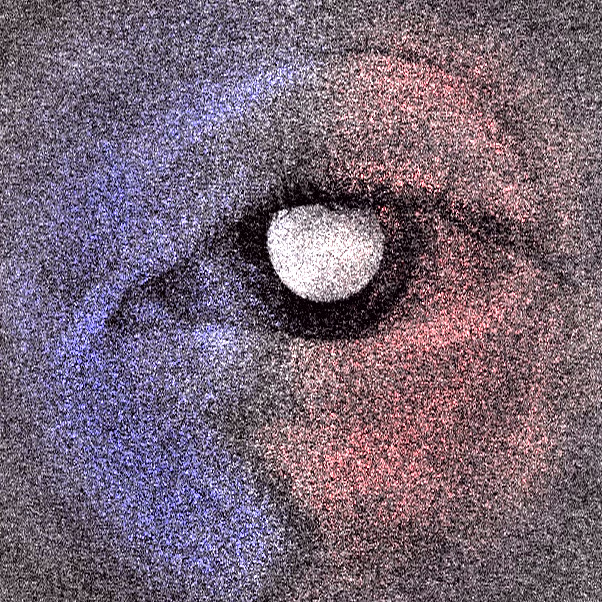}
  \caption{color composite}\label{fig:composite-color}
\end{subfigure}
\caption{\textbf{Construction of the directional color composite in Volunteer 1.} Panel (a) shows the positive-frequency zeroth Doppler moment $M_0^+$, panel (b) shows the negative-frequency zeroth Doppler moment $M_0^-$, and panel (c) shows the corresponding color composite. In the rendered composite, $M_0^+$ is encoded in red and $M_0^-$ in blue.}\label{fig:composite-construction}
\end{figure}

\begin{figure*}[t]
\centering
\begin{subfigure}[t]{0.190\textwidth}
  \centering
  \includegraphics[width=\linewidth]{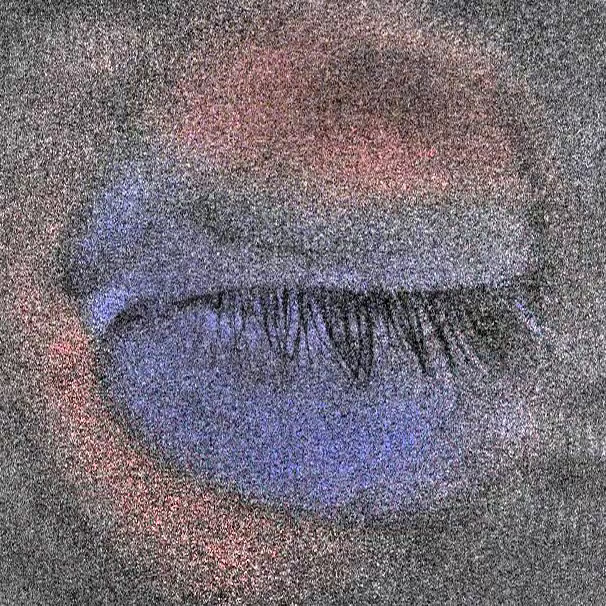}
  \caption{$t=128\,\mathrm{ms}$}\label{fig:skin-saw-128}
\end{subfigure}\hfill
\begin{subfigure}[t]{0.190\textwidth}
  \centering
  \includegraphics[width=\linewidth]{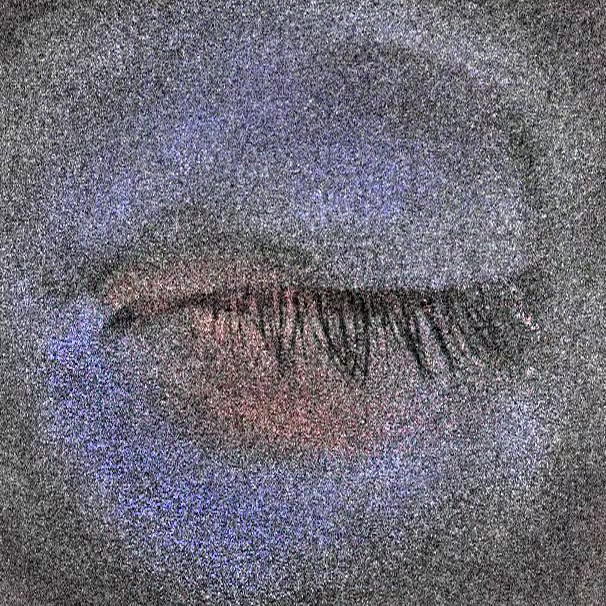}
  \caption{$t=512\,\mathrm{ms}$}\label{fig:skin-saw-512}
\end{subfigure}\hfill
\begin{subfigure}[t]{0.190\textwidth}
  \centering
  \includegraphics[width=\linewidth]{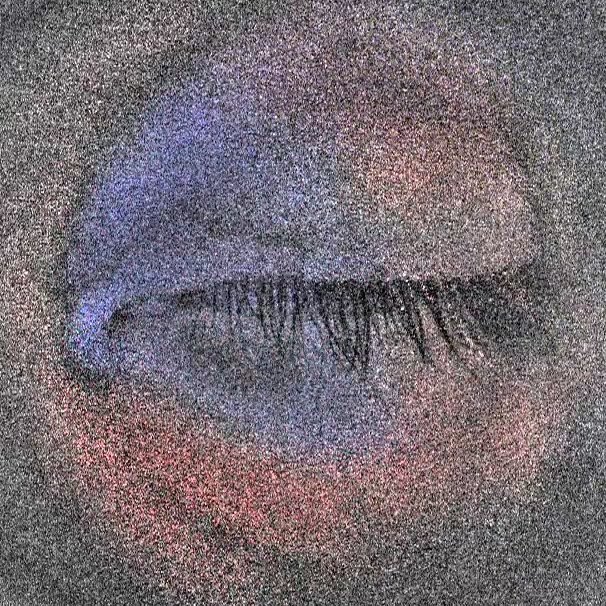}
  \caption{$t=1152\,\mathrm{ms}$}\label{fig:skin-saw-1152}
\end{subfigure}\hfill
\begin{subfigure}[t]{0.190\textwidth}
  \centering
  \includegraphics[width=\linewidth]{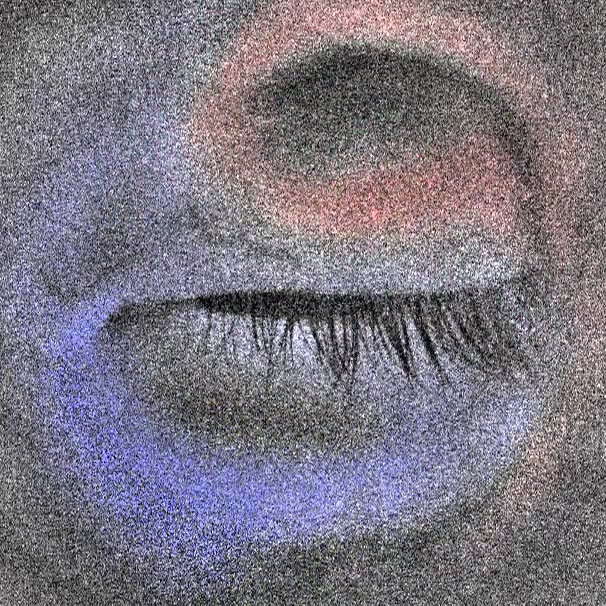}
  \caption{$t=1536\,\mathrm{ms}$}\label{fig:skin-saw-1536}
\end{subfigure}\hfill
\begin{subfigure}[t]{0.190\textwidth}
  \centering
  \includegraphics[width=\linewidth]{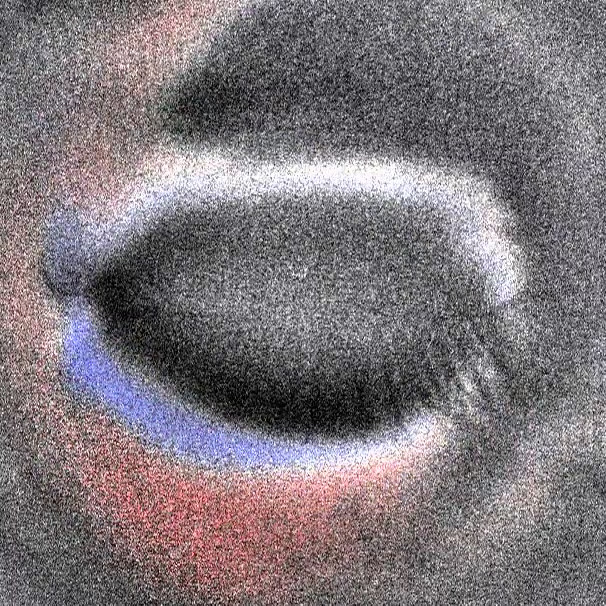}
  \caption{$t=1664\,\mathrm{ms}$}\label{fig:skin-saw-1664}
\end{subfigure}
\par\vspace{0.32em}
\begin{subfigure}[t]{0.190\textwidth}
  \centering
  \includegraphics[width=\linewidth]{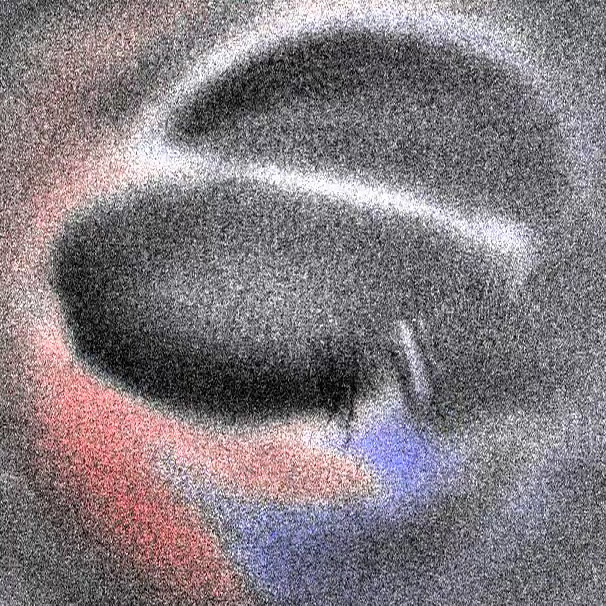}
  \caption{$t=1792\,\mathrm{ms}$}\label{fig:skin-saw-1792}
\end{subfigure}\hfill
\begin{subfigure}[t]{0.190\textwidth}
  \centering
  \includegraphics[width=\linewidth]{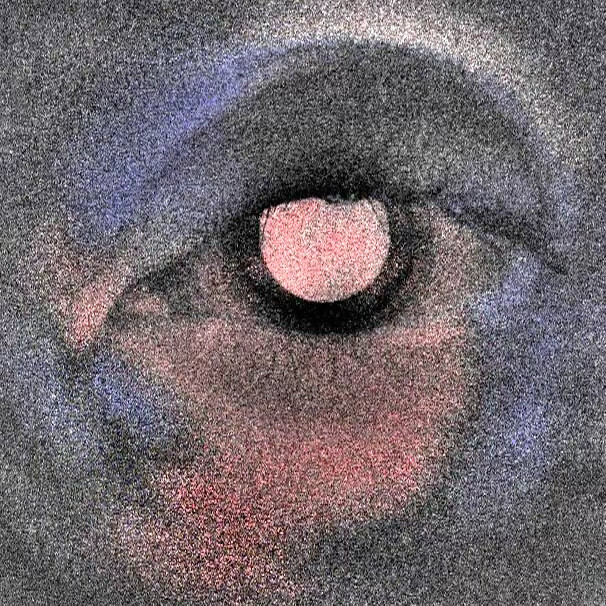}
  \caption{$t=1920\,\mathrm{ms}$}\label{fig:skin-saw-1920}
\end{subfigure}\hfill
\begin{subfigure}[t]{0.190\textwidth}
  \centering
  \includegraphics[width=\linewidth]{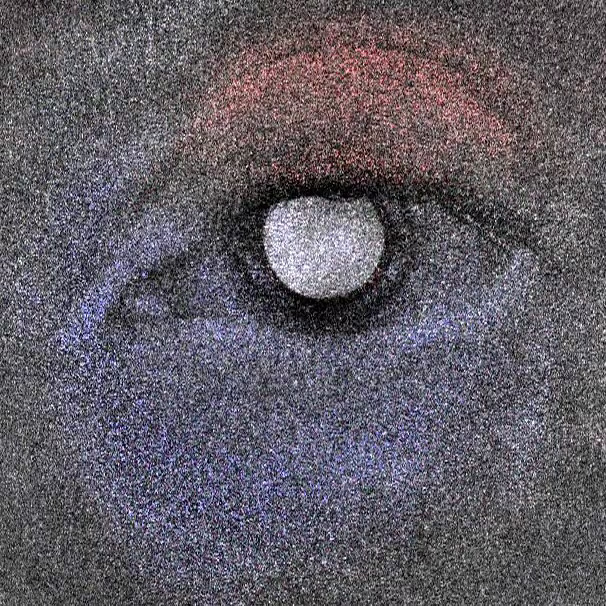}
  \caption{$t=2304\,\mathrm{ms}$}\label{fig:skin-saw-2304}
\end{subfigure}\hfill
\begin{subfigure}[t]{0.190\textwidth}
  \centering
  \includegraphics[width=\linewidth]{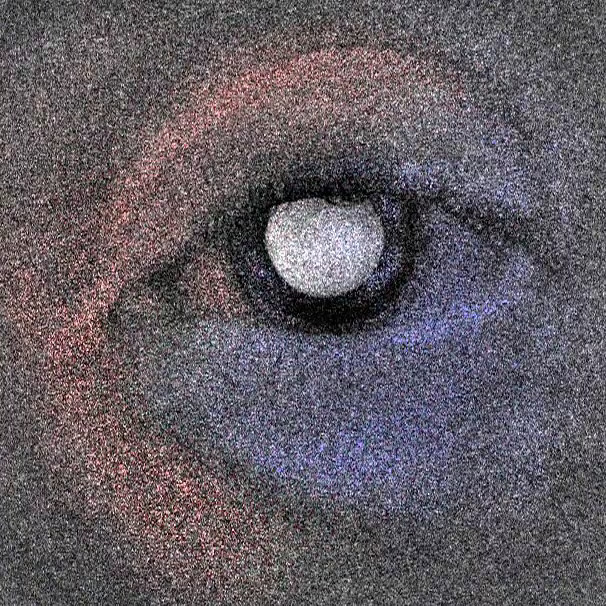}
  \caption{$t=3200\,\mathrm{ms}$}\label{fig:skin-saw-3200}
\end{subfigure}\hfill
\begin{subfigure}[t]{0.190\textwidth}
  \centering
  \includegraphics[width=\linewidth]{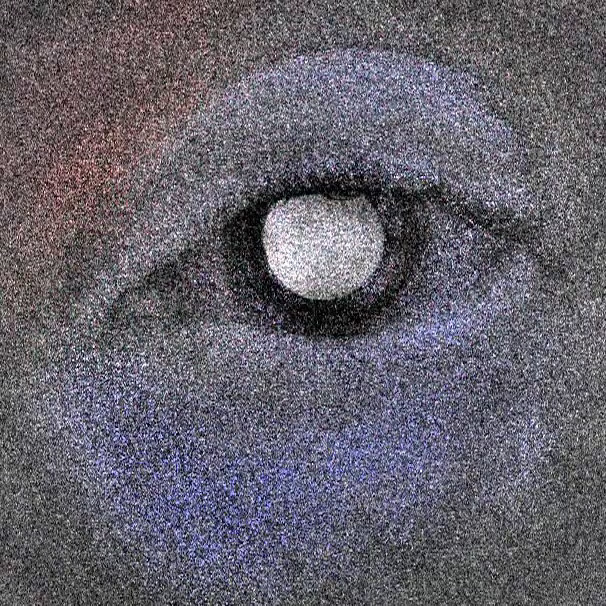}
  \caption{$t=3840\,\mathrm{ms}$}\label{fig:skin-saw-3840}
\end{subfigure}
\caption{\textbf{Directional Doppler images of propagating periocular patterns in Volunteer 1.} Ten frames extracted from the directional Doppler video ($\sim$ 4.0~s, 500 frames/s), arranged in chronological order. The recording includes eyelid opening. Red and blue encode the positive ($M_0^+$) and negative ($M_0^-$) zeroth Doppler spectral moments, respectively, with temporal and spatial DC components removed from the rendered images. Opposite spectral asymmetries in neighboring regions across the dark ridges suggest opposing line-of-sight motions. Subcaptions give the experimental time from the start of the video. The video is available at \url{https://doi.org/10.5281/zenodo.24541389}.}\label{fig:skin-saw}
\end{figure*}

\begin{figure*}[t]
\centering
\begin{subfigure}[t]{0.190\textwidth}
  \centering
  \includegraphics[width=\linewidth]{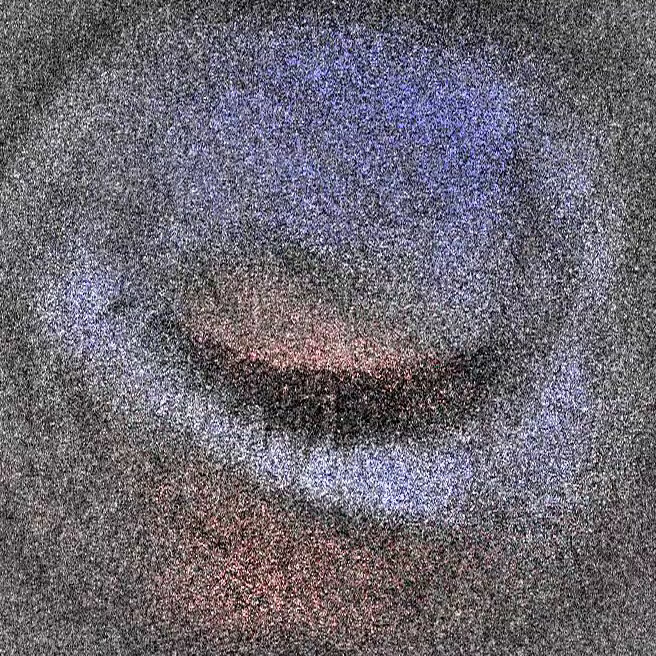}
  \caption{$t=852\,\mathrm{ms}$}\label{fig:skin-saw-v2-852}
\end{subfigure}\hfill
\begin{subfigure}[t]{0.190\textwidth}
  \centering
  \includegraphics[width=\linewidth]{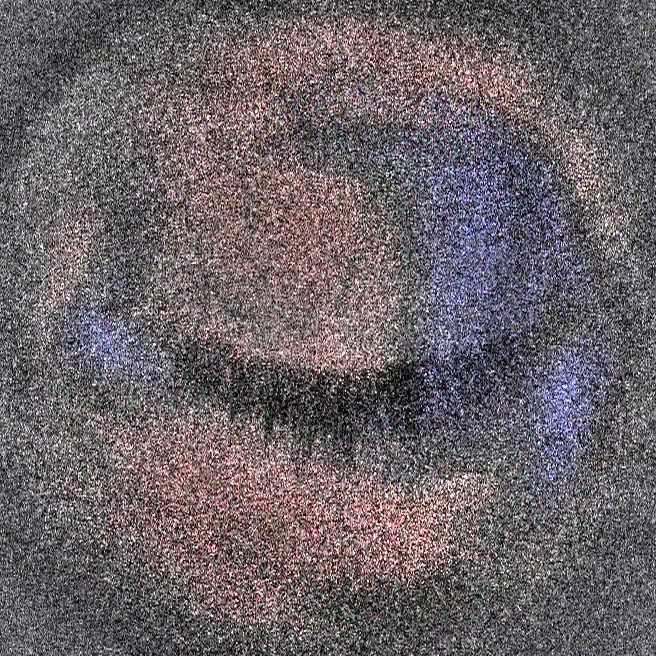}
  \caption{$t=1032\,\mathrm{ms}$}\label{fig:skin-saw-v2-1031}
\end{subfigure}\hfill
\begin{subfigure}[t]{0.190\textwidth}
  \centering
  \includegraphics[width=\linewidth]{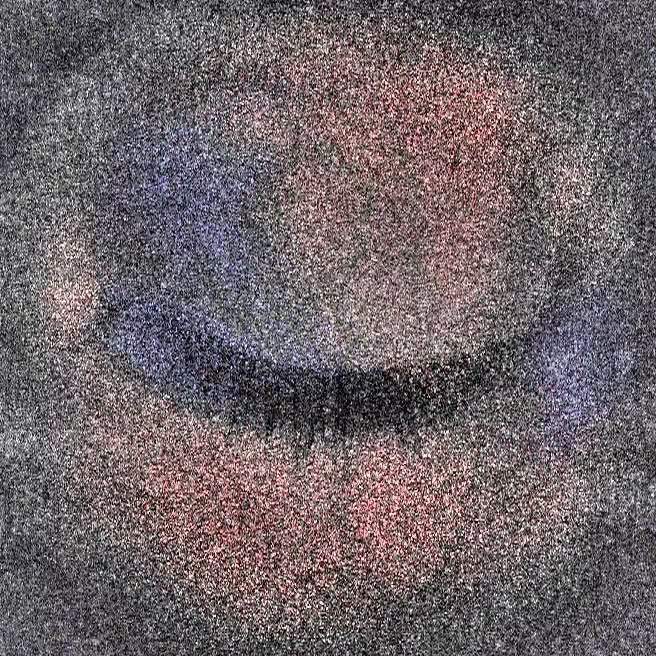}
  \caption{$t=1224\,\mathrm{ms}$}\label{fig:skin-saw-v2-1225}
\end{subfigure}\hfill
\begin{subfigure}[t]{0.190\textwidth}
  \centering
  \includegraphics[width=\linewidth]{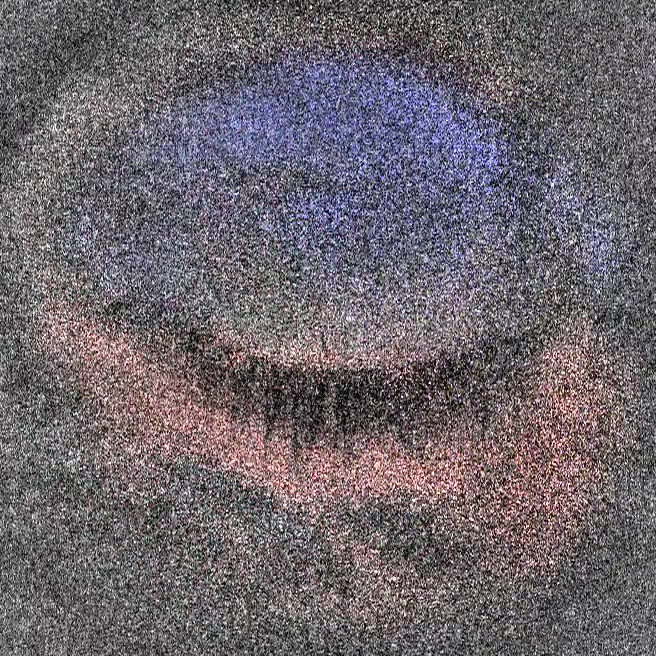}
  \caption{$t=1258\,\mathrm{ms}$}\label{fig:skin-saw-v2-1258}
\end{subfigure}\hfill
\begin{subfigure}[t]{0.190\textwidth}
  \centering
  \includegraphics[width=\linewidth]{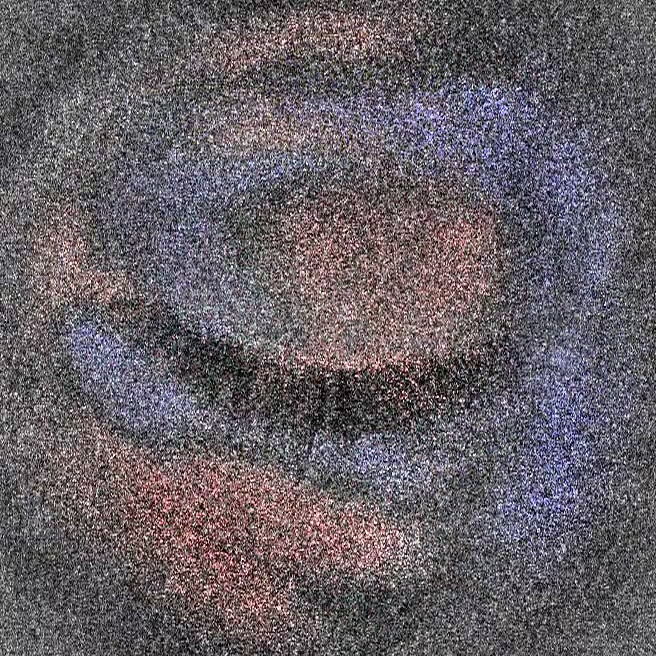}
  \caption{$t=1832\,\mathrm{ms}$}\label{fig:skin-saw-v2-1832}
\end{subfigure}
\par\vspace{0.32em}
\begin{subfigure}[t]{0.190\textwidth}
  \centering
  \includegraphics[width=\linewidth]{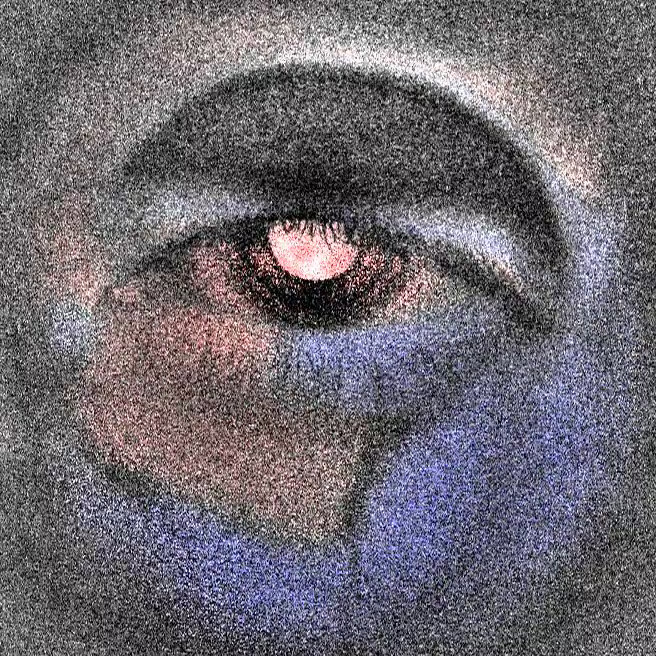}
  \caption{$t=2248\,\mathrm{ms}$}\label{fig:skin-saw-v2-2248}
\end{subfigure}\hfill
\begin{subfigure}[t]{0.190\textwidth}
  \centering
  \includegraphics[width=\linewidth]{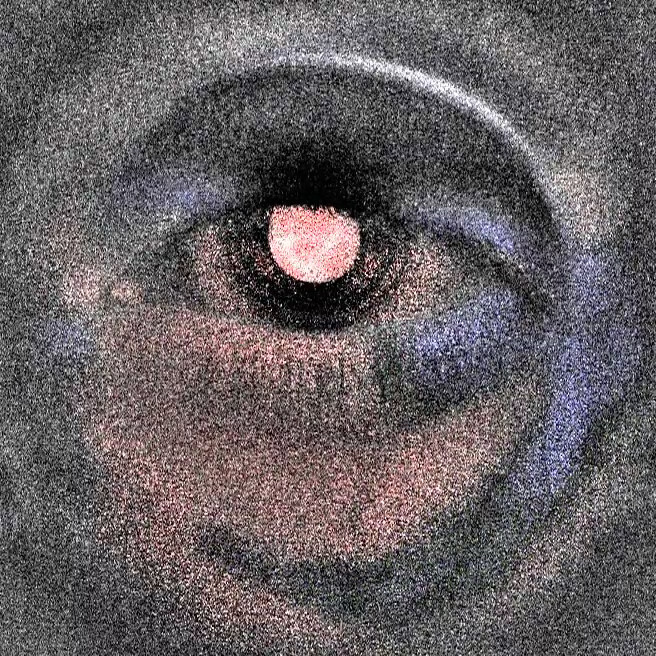}
  \caption{$t=2296\,\mathrm{ms}$}\label{fig:skin-saw-v2-2297}
\end{subfigure}\hfill
\begin{subfigure}[t]{0.190\textwidth}
  \centering
  \includegraphics[width=\linewidth]{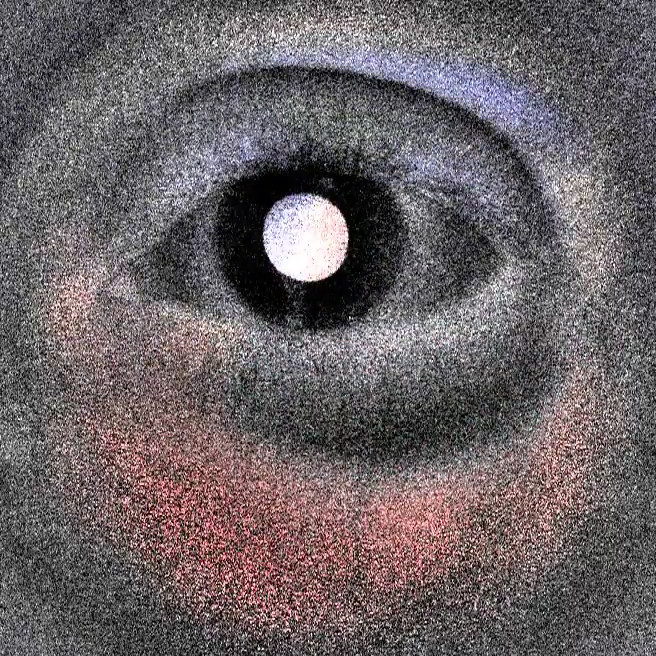}
  \caption{$t=2492\,\mathrm{ms}$}\label{fig:skin-saw-v2-2492}
\end{subfigure}\hfill
\begin{subfigure}[t]{0.190\textwidth}
  \centering
  \includegraphics[width=\linewidth]{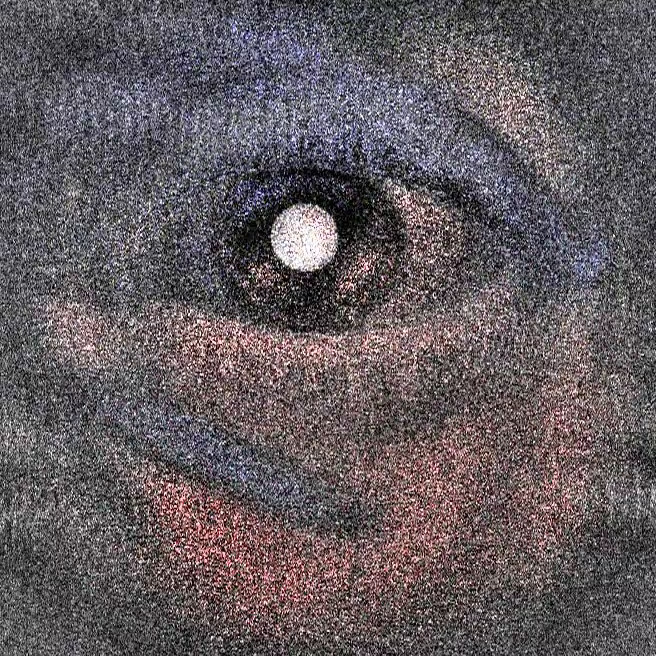}
  \caption{$t=3786\,\mathrm{ms}$}\label{fig:skin-saw-v2-3786}
\end{subfigure}\hfill
\begin{subfigure}[t]{0.190\textwidth}
  \centering
  \includegraphics[width=\linewidth]{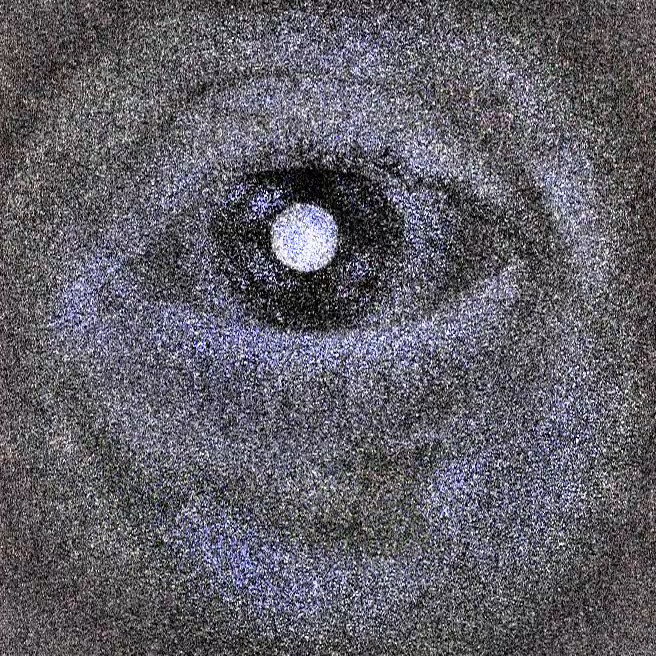}
  \caption{$t=3860\,\mathrm{ms}$}\label{fig:skin-saw-v2-3860}
\end{subfigure}
\caption{\textbf{Same as Fig.~\ref{fig:skin-saw}, for Volunteer 2.} The video is available at \url{https://doi.org/10.5281/zenodo.24504850}.}\label{fig:skin-saw-v2}
\end{figure*}

\begin{figure*}[t]
\centering
\begin{subfigure}[t]{0.190\textwidth}
  \centering
  \includegraphics[width=\linewidth]{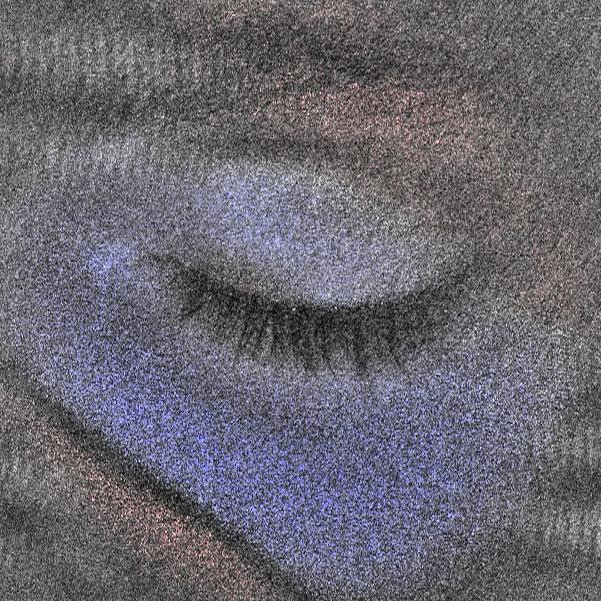}
  \caption{$t=256\,\mathrm{ms}$}\label{fig:skin-saw-v3-256}
\end{subfigure}\hfill
\begin{subfigure}[t]{0.190\textwidth}
  \centering
  \includegraphics[width=\linewidth]{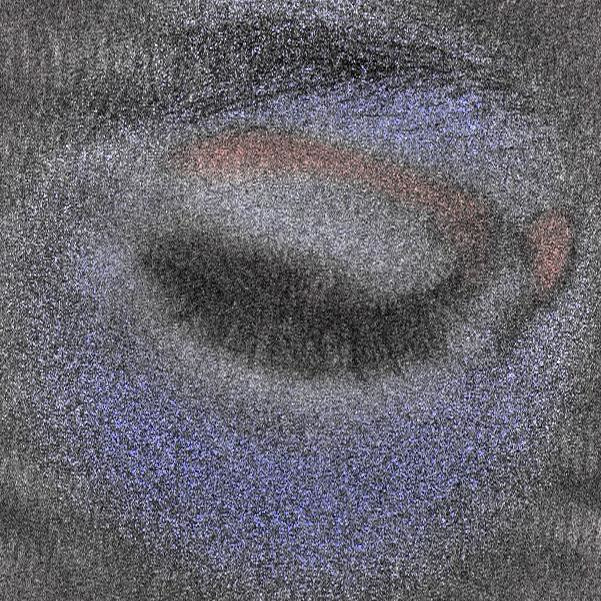}
  \caption{$t=640\,\mathrm{ms}$}\label{fig:skin-saw-v3-640}
\end{subfigure}\hfill
\begin{subfigure}[t]{0.190\textwidth}
  \centering
  \includegraphics[width=\linewidth]{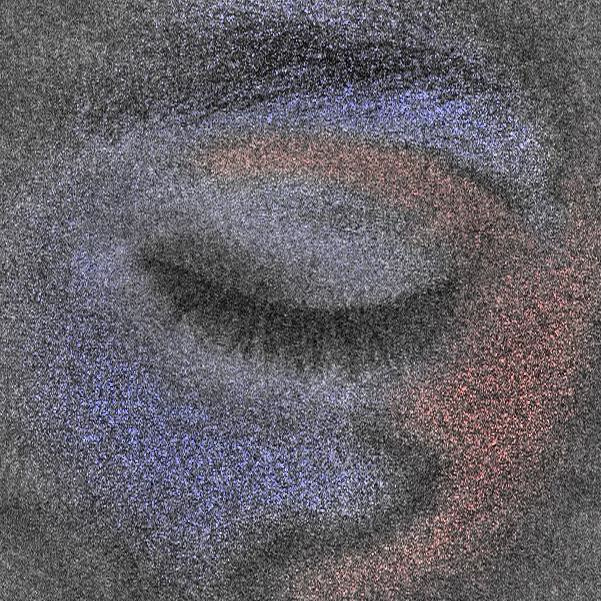}
  \caption{$t=1024\,\mathrm{ms}$}\label{fig:skin-saw-v3-1024}
\end{subfigure}\hfill
\begin{subfigure}[t]{0.190\textwidth}
  \centering
  \includegraphics[width=\linewidth]{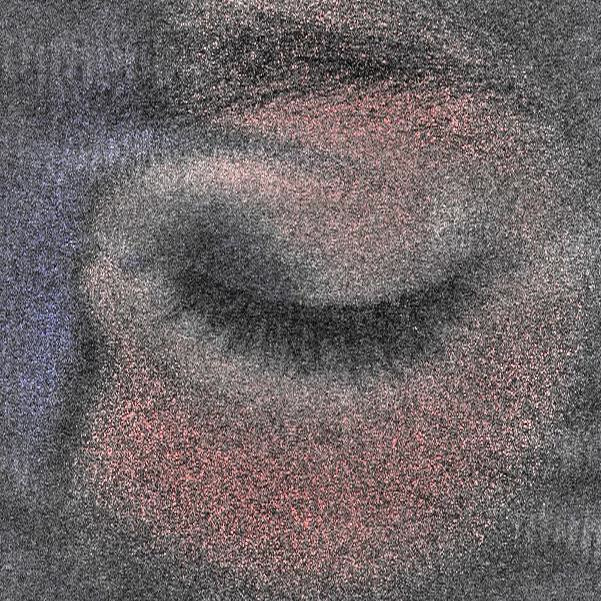}
  \caption{$t=1536\,\mathrm{ms}$}\label{fig:skin-saw-v3-1536}
\end{subfigure}\hfill
\begin{subfigure}[t]{0.190\textwidth}
  \centering
  \includegraphics[width=\linewidth]{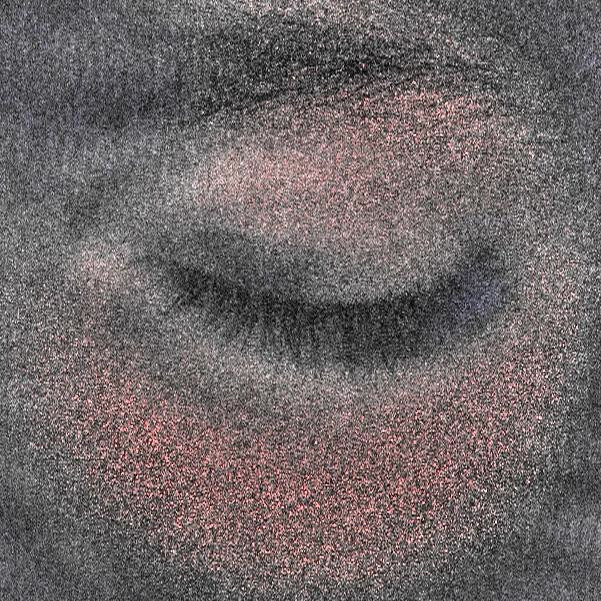}
  \caption{$t=1920\,\mathrm{ms}$}\label{fig:skin-saw-v3-1920}
\end{subfigure}
\par\vspace{0.32em}
\begin{subfigure}[t]{0.190\textwidth}
  \centering
  \includegraphics[width=\linewidth]{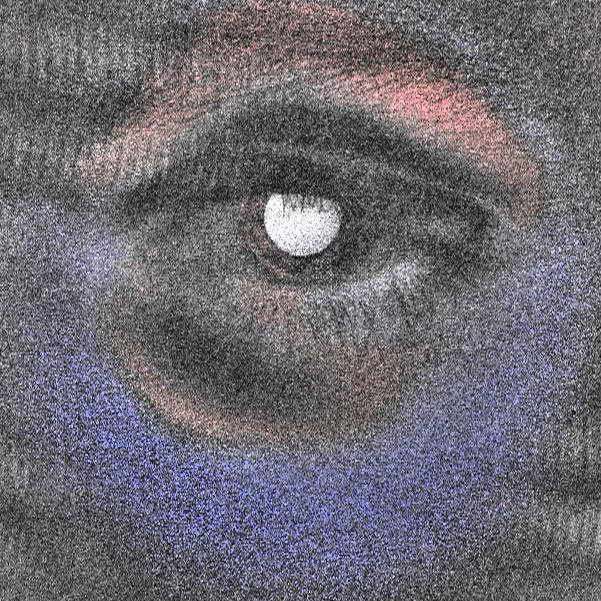}
  \caption{$t=2048\,\mathrm{ms}$}\label{fig:skin-saw-v3-2048}
\end{subfigure}\hfill
\begin{subfigure}[t]{0.190\textwidth}
  \centering
  \includegraphics[width=\linewidth]{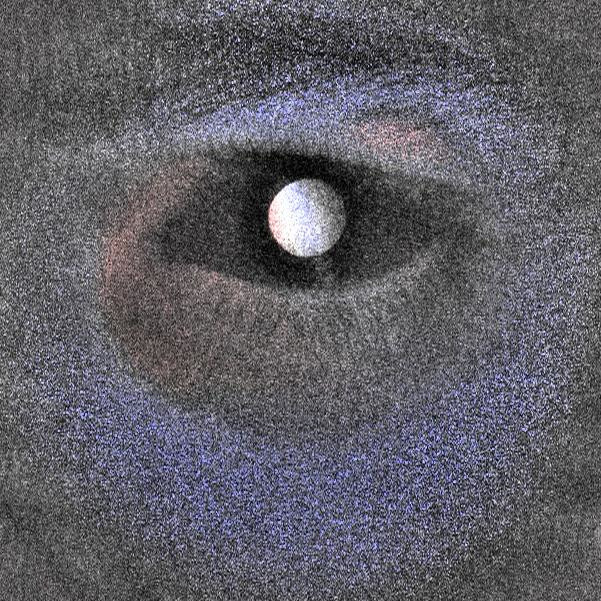}
  \caption{$t=2176\,\mathrm{ms}$}\label{fig:skin-saw-v3-2176}
\end{subfigure}\hfill
\begin{subfigure}[t]{0.190\textwidth}
  \centering
  \includegraphics[width=\linewidth]{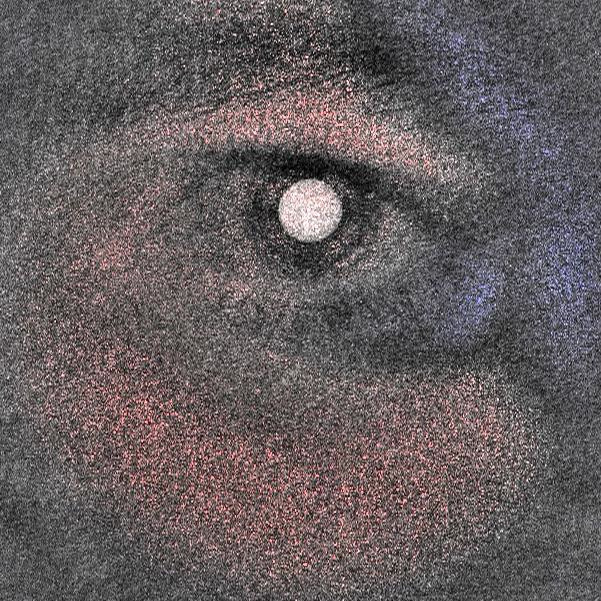}
  \caption{$t=2688\,\mathrm{ms}$}\label{fig:skin-saw-v3-2688}
\end{subfigure}\hfill
\begin{subfigure}[t]{0.190\textwidth}
  \centering
  \includegraphics[width=\linewidth]{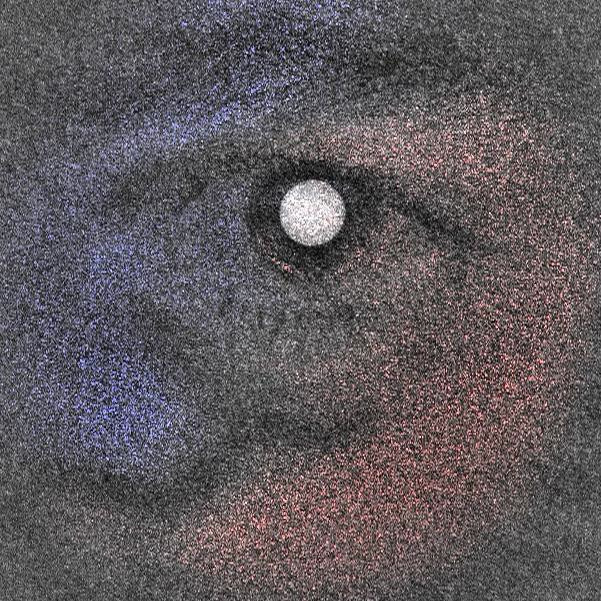}
  \caption{$t=3072\,\mathrm{ms}$}\label{fig:skin-saw-v3-3072}
\end{subfigure}\hfill
\begin{subfigure}[t]{0.190\textwidth}
  \centering
  \includegraphics[width=\linewidth]{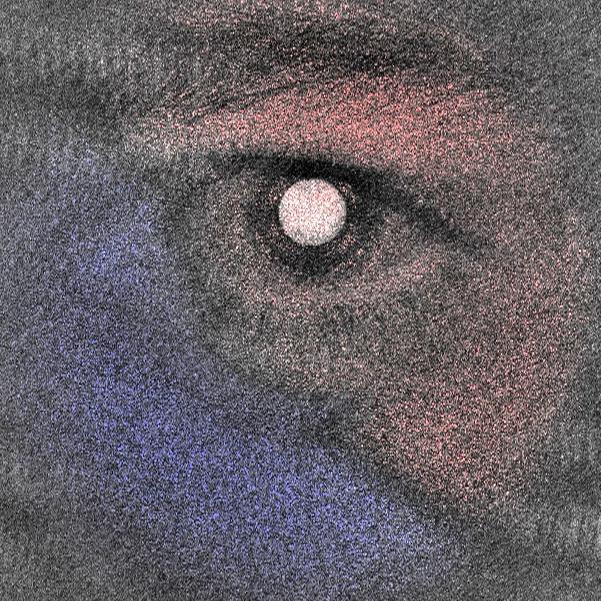}
  \caption{$t=3456\,\mathrm{ms}$}\label{fig:skin-saw-v3-3456}
\end{subfigure}
\caption{\textbf{Same as Fig.~\ref{fig:skin-saw}, for Volunteer 3.} The video is available at \url{https://doi.org/10.5281/zenodo.24570418}.}\label{fig:skin-saw-v3}
\end{figure*}

\begin{figure*}[t]
\centering
\begin{subfigure}[t]{0.190\textwidth}
  \centering
  \includegraphics[width=\linewidth]{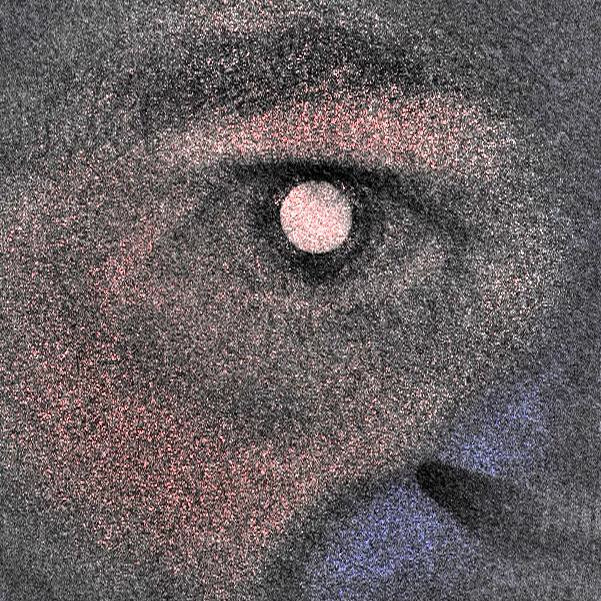}
  \caption{$t=62\,\mathrm{ms}$}\label{fig:tapping-1}
\end{subfigure}\hfill
\begin{subfigure}[t]{0.190\textwidth}
  \centering
  \includegraphics[width=\linewidth]{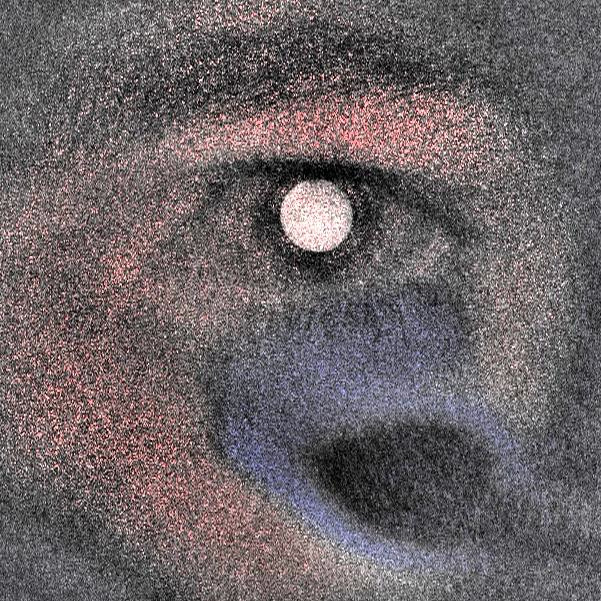}
  \caption{$t=234\,\mathrm{ms}$}\label{fig:tapping-2}
\end{subfigure}\hfill
\begin{subfigure}[t]{0.190\textwidth}
  \centering
  \includegraphics[width=\linewidth]{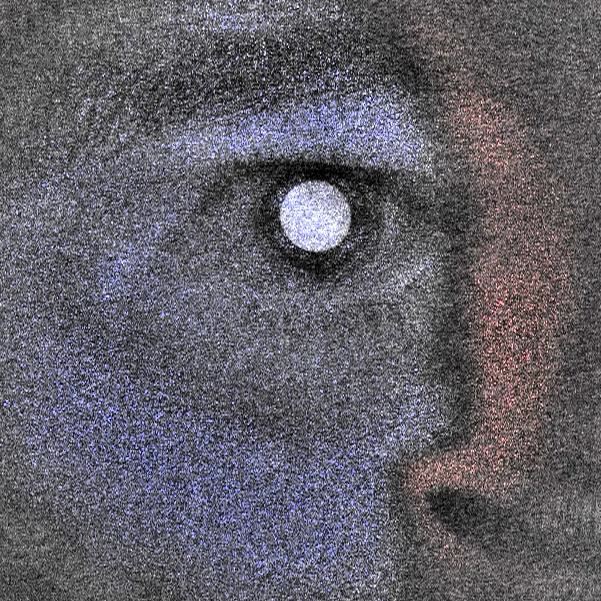}
  \caption{$t=746\,\mathrm{ms}$}\label{fig:tapping-3}
\end{subfigure}\hfill
\begin{subfigure}[t]{0.190\textwidth}
  \centering
  \includegraphics[width=\linewidth]{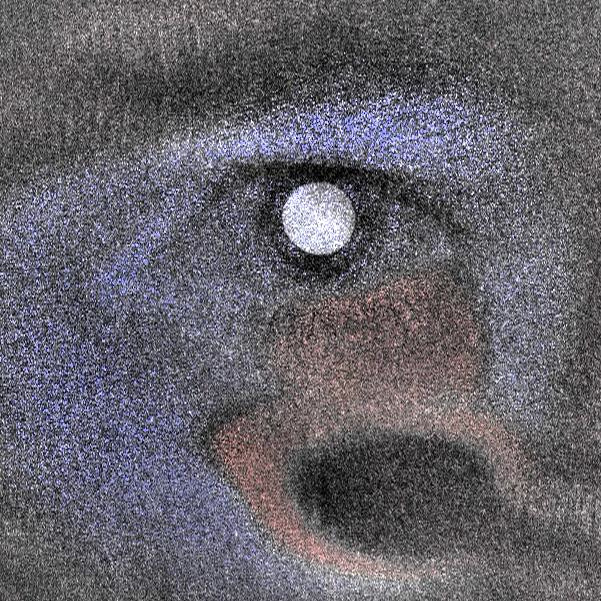}
  \caption{$t=2226\,\mathrm{ms}$}\label{fig:tapping-4}
\end{subfigure}\hfill
\begin{subfigure}[t]{0.190\textwidth}
  \centering
  \includegraphics[width=\linewidth]{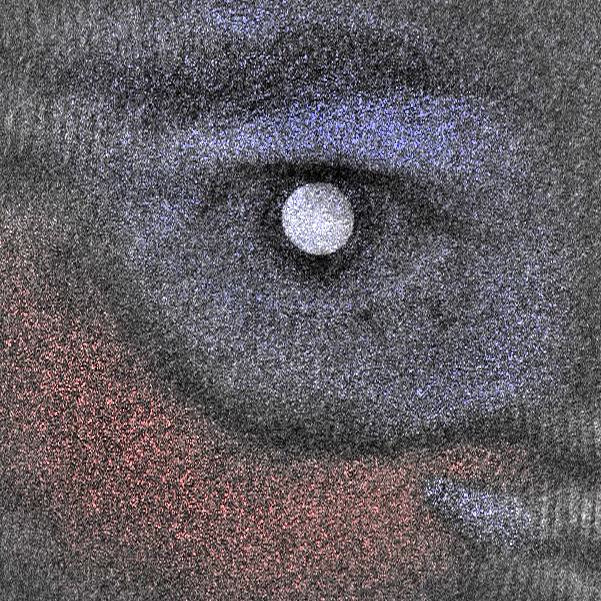}
  \caption{$t=3044\,\mathrm{ms}$}\label{fig:tapping-5}
\end{subfigure}
\caption{\textbf{Directional Doppler images during repeated pencil-tip tapping beneath the eye.} Images from an exploratory experiment performed in Volunteer~3, using the same recording and rendering protocol as in Figs.~\ref{fig:skin-saw}--\ref{fig:skin-saw-v3}. The skin beneath the eye was briefly tapped repeatedly with the tip of a pencil. Five frames are arranged in chronological order. Subcaptions give experimental times from the start of the recording (500 images/s). At contact, a localized dark fringe of approximately round shape is observed around the pencil tip, centered on the contact point. This contrast pattern was observed systematically across repeated taps. The video is available at \url{https://doi.org/10.5281/zenodo.24569985}.}\label{fig:tapping}
\end{figure*}

\needspace{4\baselineskip}\par\medskip \noindent\textsc{\bfseries Introduction}\par\nobreak\vspace{0.5\baselineskip}

Skin is a layered, anisotropic viscoelastic medium in which wave speed, dispersion and attenuation reflect tissue mechanics. Surface-wave studies using vibrometry, ultrasound and optical coherence elastography have characterized these properties~\cite{Kirkpatrick2004SkinSAW,Liang2010SkinOCE,Kearney2015SkinOptical,Feng2022LayerSkin}. Wide-field, high-speed observation remains challenging, particularly when mechanical motion must be distinguished from fluctuations due to blood flow and coherent scattering.

Shear-wave elastography has characterized healthy skin at different sites, with site-dependent repeatability~\cite{Xiang2017HealthySWE}. Contactless air-pulse optical measurements have revealed skin anisotropy~\cite{Thieulin2020SkinAnisotropy}, and shear-wave stimulation has been investigated in engineered skin~\cite{Qiao2024ContactlessSWS}.

Ultrahigh-speed laser Doppler holography (LDH) reconstructs coherent fluctuations from full-field interferograms and has been used in ocular and cutaneous vascular imaging~\cite{Puyo2018,Puyo2020SVD,Fischer2026SkinPreprint}. Comparing the positive and negative parts of the Doppler spectrum provides sensitivity to motion along the optical axis; this directional asymmetry was established for retinal vessels by Puyo \emph{et al.}~\cite{Puyo2018,Puyo2021Axial}. The reversal of Doppler spectral asymmetry across periocular fronts is compatible with Rayleigh-type surface motion, among other possible mechanical contributions. Both local tissue motion and deformation may modulate coherent optical interference, with complementary contributions to the observed contrast.

Here we investigate naturally occurring propagating periocular Doppler patterns and mechanically induced local perturbations, exploring their potential for wave-based and deformation-sensitive elastography.

\needspace{4\baselineskip}\par\medskip \noindent\textsc{\bfseries State of the art}\par\nobreak\vspace{0.5\baselineskip}

\par\medskip \noindent\textbf{Holographic visualization of soft-tissue surface waves.} Li \emph{et al.} imaged driven surface acoustic waves in soft-tissue phantoms by digital holographic interferometry~\cite{Li2011HolographicSAW}; Mohan and Oldenburg used multifrequency holographic measurements to reconstruct depth-dependent elasticity~\cite{Mohan2012HolographicSAW}; Leclercq \emph{et al.} reconstructed vibration amplitude and phase on \emph{human facial skin} using high-speed Fresnel holography~\cite{Leclercq2013FacialSAW}. Bencteux \emph{et al.} used heterodyne holography to image blood-flow-induced out-of-plane motion of human skin~\cite{Bencteux2015Pulsatile}. Marmin \emph{et al.} demonstrated full-field passive holographic elastography through diffuse-wave correlations~\cite{Marmin2020PassiveHolography}, developed time-of-flight and noise-correlation-inspired algorithms for quantitative elastography~\cite{Marmin2021NCiHolography}, and extended noise-correlation imaging to in-plane mechanical anisotropy~\cite{Marmin2024Anisotropy}. Thus, holographic skin-wave imaging and passive elastography are established. The present distinction is the combination of rapidly changing ridge geometries and directional Doppler contrast.

\par\medskip \noindent\textbf{Surface-wave elastography of human skin.} Laser speckle displacement tracking and laser Doppler vibrometry linked skin surface-wave propagation and attenuation to viscoelasticity~\cite{Kirkpatrick2004SkinSAW,Tabatabai2013LDVSkin,Kearney2015SkinOptical}. Dynamic OCT-based elastography revealed sensitivity of mechanically induced skin waves to body site, direction, hydration, and skin layering~\cite{Liang2010SkinOCE,Li2012SkinSurfaceWave}. Higher-frequency and broadband optical coherence elastography extends these measurements to layer-sensitive and anisotropic behavior~\cite{Feng2022LayerSkin,Kirby2022SkinAnisotropy,Feng2023Wideband}. More recent guided-wave analysis shows that subcutaneous thickness and the state of underlying muscle can influence inference from the skin surface~\cite{Ma2024LayerMuscle}. Shear-wave propagation also depends on skin and fat-layer properties, skin thickness, propagation distance, and excitation frequency~\cite{Pereira1990SkinWave}. High-resolution ultrasound elastography tracked mechanically generated 300-Hz shear displacements in thin human-skin layers~\cite{Gennisson2004SkinElastography}, while shear-wave spectroscopy showed why guided-wave dispersion in sub-wavelength layers must be interpreted using appropriate boundary conditions rather than a homogeneous-medium speed-to-modulus conversion~\cite{Nguyen2011LayeredShear}. Supersonic shear imaging with multilayer inversion enabled in-vivo estimates of anisotropic dermal shear properties~\cite{Luo2015DermisSSI}. These results establish neither proportionality between dark Doppler ridges and displacement nor the adequacy of a Rayleigh half-space model for periocular skin.

\par\medskip \noindent\textbf{Natural mechanical excitation and physiological coupling.} Without external excitation, passive elastography exploits endogenous motion from muscle activity, arterial pulsatility, and breathing as a distributed mechanical-wave field~\cite{Giammarinaro2018ShearSources,Gallot2011Passive}. Sabra \emph{et al.} retrieved shear-wave information from naturally occurring skeletal-muscle noise during contraction~\cite{Sabra2007MuscleNoise}, and Baranger \emph{et al.} showed that nonlinear arterial pulse-wave propagation under brachial-cuff compression radiates shear vibrations into surrounding tissue~\cite{Baranger2023Korotkoff}. This demonstrates vascular-to-tissue coupling under cuff perturbation, not spontaneous periocular wave generation. Passive optical coherence elastography exploited natural pulsatile displacements in the rat eye~\cite{Nguyen2016DiffuseOCE}, while ultrafast ultrasound has recovered cardiac- and breathing-related tissue motion without externally driven shear waves~\cite{Zucker2025PhysioFUS}. Naturally excited flexural waves have been studied in retinal and carotid vessels~\cite{LaloyBorgna2023Flexural}. These mechanisms suggest plausible sources of skin-surface dynamics.

\par\medskip \noindent\textbf{Coherent optical signatures of tissue deformation.} Mechanical motion of scattering structures can modulate the optical phase and temporal decorrelation of coherent speckle. Strain-induced decorrelation results from \emph{relative} motions of unresolved scatterers and need not follow bulk tissue displacement, as documented in optical coherence elastography~\cite{Chin2014OCE, Zaitsev2015SpeckleStrain}. Shear waves can also be tracked through laser speckle contrast changes, including multiple interacting waves~\cite{Cheng2015SWOptical,Li2015DualShear}.

\needspace{4\baselineskip}\par\medskip \noindent\textsc{\bfseries Methods}\par\nobreak\vspace{0.5\baselineskip}

\par\medskip \noindent\textbf{Optical setup and recording.} The present study uses the same optical instrument and recording procedure as the skin-LDH study of blood flow beneath the eyelid and periocular skin~\cite{Fischer2026SkinPreprint,SkinRawDataset2026}. The on-axis Mach--Zehnder LDH instrument operated at approximately 852~nm with a Thorlabs FPV852P diode source divided between illumination and reference arms (90:10 power ratio) through polarization-maintaining fibers. Diffuse illumination was produced by a Thorlabs ED1-C20-MD engineered $20^\circ$ top-hat diffuser and a relay with 60-, 60-, and 25-mm focal-length lenses. Cross-polarized backscattered light was interfered with the reference field and recorded using a Phantom S711 camera (Ametek Vision Research), over $768\times512$ sensor pixels of 20~$\mu$m pitch. The source study estimates a reconstructed image pitch of approximately 100~$\mu$m.

\par\medskip \noindent\textbf{Recording procedure.} Three volunteers were recorded using the same acquisition and rendering protocol. Each recording included an eyelid-opening event during the approximately 4-s movie. All three volunteers provided written informed consent, and recordings followed the same procedures in accordance with the Declaration of Helsinki as in the companion study. Both eyes of the original healthy 25-year-old male volunteer were recorded in that study. The optical power at the diffuse focal spot was 10~mW, distributed over approximately $5\times5$~cm$^2$ of the eyelid and surrounding facial skin. Each acquisition comprised 65,536 interferograms at approximately 16,000~frames/s (about 62~$\mu$s between frames), with a 58-$\mu$s exposure, giving approximately 4.1~s per recording. Acquisition and real-time rendering were performed with Holovibes v14.14.1~\cite{Holovibes14141}, using Fresnel propagation at 508~mm. Eyelid opening in the spontaneous-wave recordings was not a controlled mechanical excitation. In a separate exploratory recording, Volunteer~3 received repeated brief pencil-tip taps on the skin beneath the eye, using the same acquisition and rendering protocol.

\par
\begin{figure}[!tp]
\centering
\begin{subfigure}[t]{0.48\linewidth}
\centering
\includegraphics[width=\linewidth]{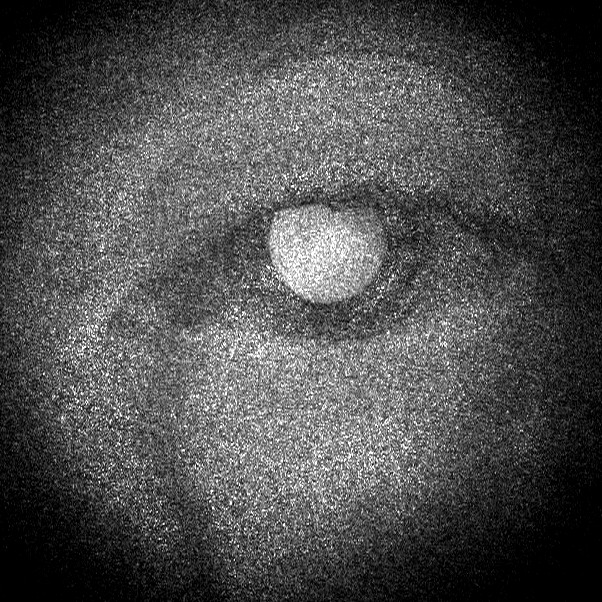}
\caption{$t=2.698\,\mathrm{s}$}
\end{subfigure}\hfill
\begin{subfigure}[t]{0.48\linewidth}
\centering
\includegraphics[width=\linewidth]{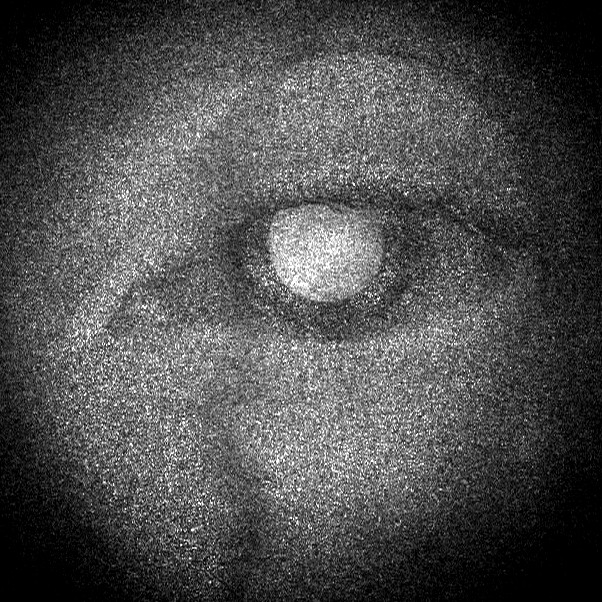}
\caption{$t=2.714\,\mathrm{s}$}
\end{subfigure}
\par\smallskip
\begin{subfigure}[t]{0.48\linewidth}
\centering
\includegraphics[width=\linewidth]{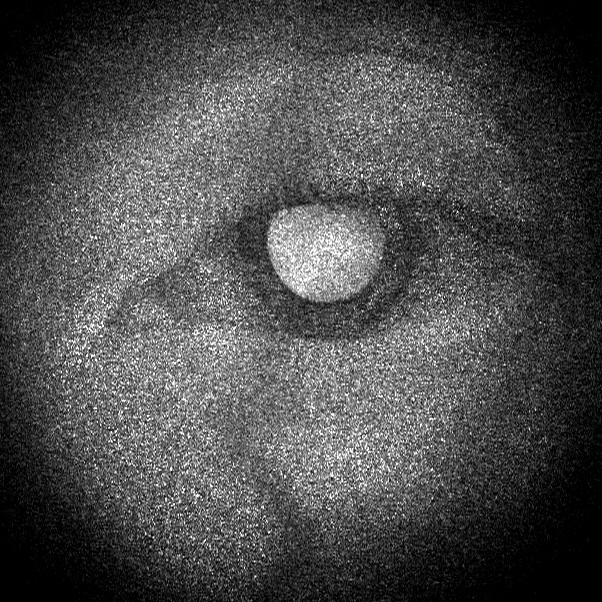}
\caption{$t=2.727\,\mathrm{s}$}
\end{subfigure}\hfill
\begin{subfigure}[t]{0.48\linewidth}
\centering
\includegraphics[width=\linewidth]{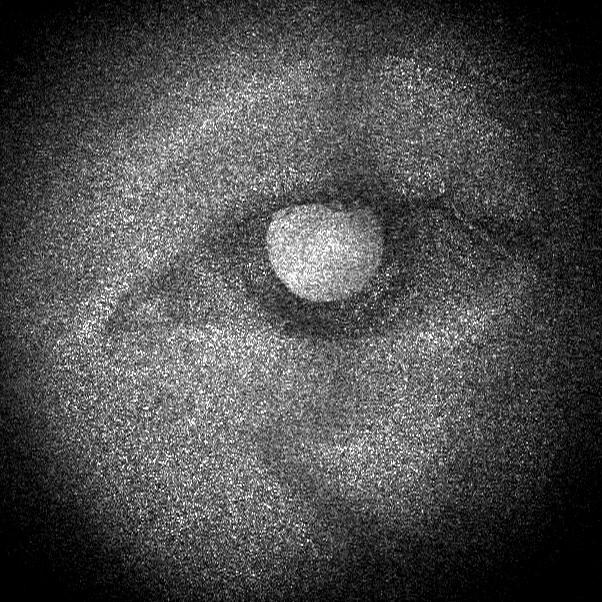}
\caption{$t=2.740\,\mathrm{s}$}
\end{subfigure}
\par\smallskip
\begin{subfigure}[t]{\linewidth}
\centering
\includegraphics[width=\linewidth]{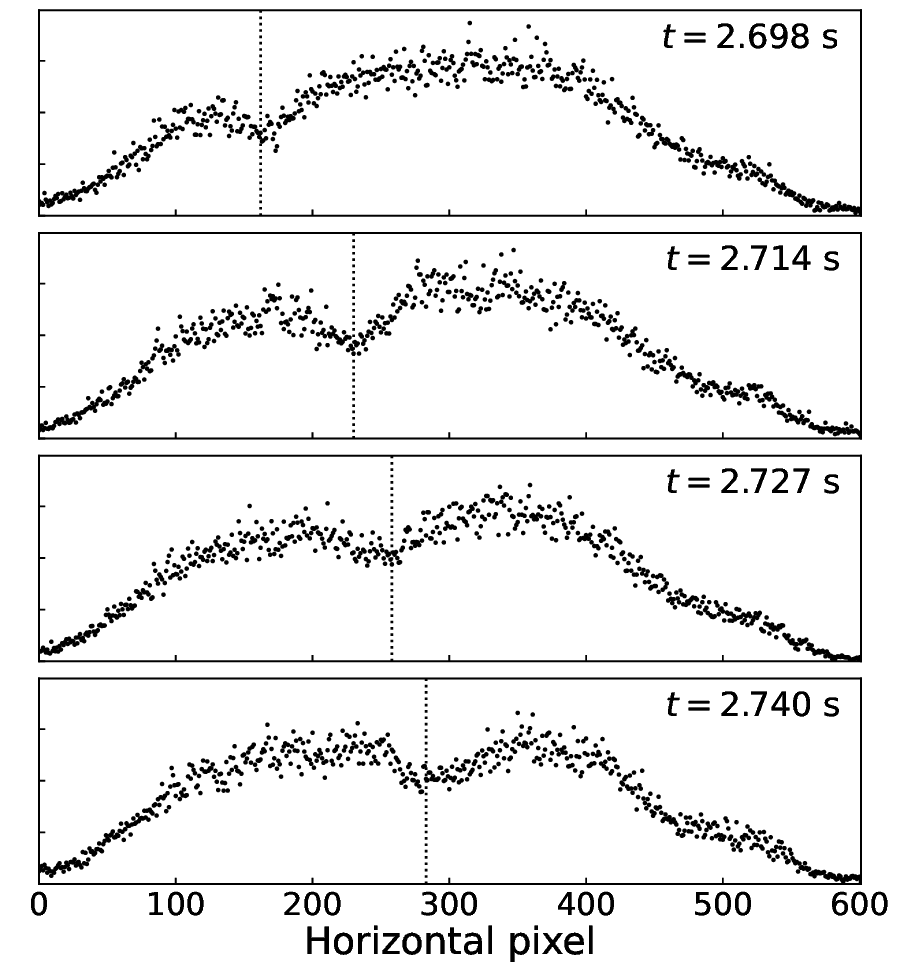}
\caption{Vertically averaged profiles}
\end{subfigure}
\caption{\textbf{Dark-ridge tracking in Volunteer 1.} Rendered $M_0$ images (a)--(d) and vertically averaged profiles (e) over a 37-pixel strip near row 462. Dotted lines mark estimated ridge centers; intensities share a common arbitrary-unit scale.}\label{fig:ridge-profile}
\end{figure}

\medskip \noindent\textbf{Signed Doppler spectral analysis.} The Doppler spectrum is evaluated in sliding windows of 32 consecutive interferograms, corresponding to an analysis window of approximately 2~ms at 16~kHz, with a stride of 16 interferograms (1~ms). The zeroth spectral moments $M_0^+$ and $M_0^-$ are obtained by integrating the Doppler spectral power over the positive- and negative-frequency portions of the nominal Nyquist band, respectively ($\pm8$~kHz). The zero-frequency (DC) bin is excluded. The total zeroth moment is $M_0=M_0^++M_0^-$. Composite images were rendered with HoloDoppler v1.6~\cite{HoloDoppler16}, encoding $M_0^+$ in red and $M_0^-$ in blue. The temporal and spatial DC components of the rendered images are removed by filtering. Figure~\ref{fig:composite-construction} illustrates the color mapping. The nominal rendering cadence is 1000 images/s. The exported directional videos used for Figs.~\ref{fig:skin-saw}--\ref{fig:tapping} retain one rendered frame out of two, corresponding to an experimental cadence of 500 images/s. The $M_0$ sequence used in Fig.~\ref{fig:ridge-profile} retains the full experimental cadence of 1000 images/s. The sign of $M_0^+-M_0^-$ describes the imbalance of positive- and negative-frequency spectral powers, not the sign of the first spectral moment. Under suitable scattering and sampling conditions, this asymmetry provides directional contrast associated with axial motion~\cite{Puyo2018,Puyo2021Axial}.

\needspace{4\baselineskip}\par\medskip \noindent\textsc{\bfseries Results}\par\nobreak\vspace{0.5\baselineskip}

\par\medskip \noindent\textbf{Propagating dark ridges.} The images contain \emph{thick, dark, sharply delineated, undulating contours} that represent local drops in Doppler-rendered signal. Under the reported imaging conditions, the naturally occurring dark wavefronts are a few millimetres thick. The ridges trace broad crescent-shaped arcs, nested bands and occasionally nearly closed loops; individual contours sometimes maintain recognizable geometry before bending or reorganizing. Such behavior could reflect interference between mechanical waves in layered tissue.

The dark ridges bend, change curvature and reorganize while the eyelid remains closed, before the opening event.

\par\medskip \noindent\textbf{Opposite Doppler spectral asymmetries across the fronts.} Neighboring regions on opposite sides of propagating ridges systematically display opposite spectral asymmetries, with predominance of positive-frequency power on one side and negative-frequency power on the other. This directional signature is compatible with opposing line-of-sight motions. The directional composites in Figs.~\ref{fig:skin-saw}--\ref{fig:skin-saw-v3} illustrate these patterns: red and blue indicate predominance of positive and negative spectral power, respectively.

\par\medskip \noindent\textbf{Observations across volunteers.} All three recordings showed evolving periocular dark ridges with opposite directional Doppler contrasts across the fronts, despite variations in ridge geometry between volunteers and over time. Representative images from the three volunteers are shown in Figs.~\ref{fig:skin-saw}--\ref{fig:skin-saw-v3}, from their respective videos of $\sim$ 4.0~s.

\par\medskip \noindent\textbf{Exploratory tapping experiment.} In Volunteer~3, repeated light pencil-tip taps beneath the eye were recorded using the same protocol. At the moment of contact, a localized dark fringe of approximately round shape appeared systematically around the pencil tip, centered on the contact point. This observation supports sensitivity to localized mechanical perturbations. Figure~\ref{fig:tapping} illustrates repeated tapping and the associated changes in local contrast.

\par\medskip \noindent\textbf{Apparent propagation speed.} The fastest dark ridges visually observed in the sequence have a maximum apparent speed of approximately 5~m/s, inferred from a displacement of order 5~cm over about 10~ms (approximately five displayed frames in the directional Doppler video). This visual estimate of optical-pattern speed has no quantified uncertainty and is not a calibrated mechanical-wave velocity. Published skin-wave speeds include approximately 3~m/s in porcine skin~\cite{Kirkpatrick2004SkinSAW}, $5.12\pm0.68$~m/s at the human wrist~\cite{ParmarSingh2024TwoBeam}, and several meters per second across human skin sites~\cite{Zhang2024VPNet}. Such mechanical-wave measurements are not directly comparable with the apparent velocities of spontaneous Doppler patterns; numerical agreement may be coincidental.

\par\medskip \noindent\textbf{Ridge thickness and tracking.} Figure~\ref{fig:ridge-profile} shows four successive selected frames of the rendered total Doppler moment $M_0$ in Volunteer~1 and transverse profiles obtained by averaging a 37-pixel-high horizontal strip around vertical pixel 462. For a locally vertical ridge, the full width of a local dip at half depth, at the level $(p_{\mathrm{bg}}+p_{\min})/2$ defined by a local baseline and minimum, provides an estimate of apparent ridge thickness. Tracking the position of the local minimum can also provide an estimate of apparent propagation speed. The local intensity minimum shifts by approximately 120 pixels over 42~ms, illustrating the feasibility of tracking dark-ridge propagation and apparent thickness. The profiles shown here are obtained from rendered video intensities; quantitative Doppler power measurements require the underlying moment arrays. Calibrated thickness and speed measurements across multiple ridges and volunteers remain to be performed. The present thickness estimate of a few millimetres is approximate and does not represent the mechanical wavelength.

\needspace{4\baselineskip}\par\medskip \noindent\textsc{\bfseries Discussion}\par\nobreak\vspace{0.5\baselineskip}

\par\medskip \noindent\textbf{Origin of dark fringes, ridges and patches.} Dynamic light scattering within skin produces a distribution of Doppler shifts governed by the motion of tissue scatterers and the optical scattering geometry~\cite{Auray2026VelocityProxy}. The estimated sensor-side numerical aperture (NA) at the eyepiece is 0.015 horizontally and 0.010 vertically, with an on-axis fringe-sampling limit of 0.021. The estimated object-side NA at the skin is 0.0025 horizontally and 0.0017 vertically at the field center~\cite{Fischer2026SkinPreprint}. The collection angles constrain the detected wavevectors, but not the full distribution of scattering vectors in diffusely illuminated tissue. Direct backscattering from moving structures and multiple scattering, in which frequency shifts accumulate over successive interactions, can both contribute. Rapid axial motion, relative scatterer motion and ensemble body motion can thus modulate the measured spectra. Relative motion within deforming tissue also changes coherent phase and speckle decorrelation~\cite{Chin2014OCE,Zaitsev2015SpeckleStrain,Cheng2015SWOptical,Li2015DualShear}.

At 16~kHz, the nominal unambiguous Doppler band is $\pm8$~kHz, corresponding to an axial speed of approximately 3.4~mm/s for nearly axial direct backscattering in air at 852~nm, distinct from mechanical wave propagation speed. Finite exposure attenuates interferometric power by $H(f)=\mathrm{sinc}^2(\pi fT_{\mathrm{exp}})$, with $\mathrm{sinc}(u)=\sin(u)/u$. The exposure-weighted total power before sampling is the integral of $S(f)H(f)$ over $f$, where $S(f)$ is the underlying local heterodyne power spectrum. For $T_{\mathrm{exp}}=58~\mu$s, $H(8~\mathrm{kHz})\simeq0.465$ and its first zero occurs near 17.2~kHz. High-frequency shifts may therefore be attenuated before sampling; shifts outside the Nyquist band may also alias rather than disappear. The displayed moments further depend on discrete sampling, DC exclusion and display filtering. Unshifted light excluded with the DC bin and local optical absorption may also contribute to dark contrast.

The dark ridge separating regions of opposite spectral asymmetry may correspond to strong local dynamic deformation. Velocity gradients, such as $\partial v_z/\partial x$ transverse to the ridge, could broaden the distribution of Doppler shifts within the optically resolved tissue volume, reducing the detected power. A single gradient does not determine the strain-rate tensor, and the dark contrast is not a unique measure of deformation.

\par\medskip \noindent\textbf{Mechanical-wave identification and apparent front velocity.} In the absence of controlled mechanical excitation, the observed patterns may result from the superposition and interference of mechanical waves with different frequencies, propagation directions and modal properties, potentially excited by physiological activity such as muscle motion, arterial pulsatility and respiration~\cite{Sabra2007MuscleNoise,Gallot2011Passive,Baranger2023Korotkoff}. Reversal of the directional spectral asymmetry is compatible with Rayleigh-type surface motion, but other guided or flexural modes and collective tissue motion may produce similar contrast. For an isolated monochromatic Rayleigh wave, a transition between opposite axial velocities would travel at the phase velocity if the optical ridge tracks that transition. In a superposition of waves, the apparent velocity of an interference pattern need not correspond to any individual phase or group velocity. For example, counterpropagating waves can form stationary nodes; slowly moving interference patterns can likewise arise from waves traveling at several meters per second. Controlled-excitation studies commonly infer group velocity from time-of-flight measurements or phase velocity from frequency-resolved analysis. The apparent optical-pattern velocities reported here are distinct observables, and their agreement with literature values would not establish a mechanical-wave mode. The directional images do not provide calibrated displacement or velocity fields, and the precise origin of the ridges remains unknown. Independent vector-sensitive vibrometry or phase-sensitive optical coherence elastography would help establish the mechanical origin. Elasticity inference requires an appropriate layered, dispersive wave model~\cite{Kirkpatrick2004SkinSAW,Feng2022LayerSkin,Ma2024LayerMuscle}.

\par\medskip \noindent\textbf{Temporal resolution and apparent ridge thickness.} Apparent fringe thickness may depend on three factors: the spatial extent of the underlying motion and deformation field, the optical and temporal detection transfer functions, and the duration of the spectral analysis window. The 32-interferogram window spans approximately 2~ms, with successive analyses 1~ms apart. At an apparent speed of 5~m/s, the corresponding travel distances would be 10 and 5~mm, respectively, comparable to or larger than the observed fringe thickness. These distances are not direct estimates of spatial blur, since the spectral estimator is nonlinear. Varying the window length and stride would help determine how the spatiotemporal response affects ridge profiles and speed estimates.

\par\medskip \noindent\textbf{Ensemble tissue motion.} Ensemble body motion relative to the interferometer and collective motion of exposed tissues, notably during eyelid opening, generate Doppler shifts that may be spurious for local wave-velocity inference. A local rocking or tilting motion of the skin can produce a nodal line across which the velocity component along the collection direction changes sign. In the near-backscattering approximation, Doppler shifts approach zero near this node, and DC exclusion can reduce the detected signal, forming a dark ridge between regions of opposite spectral asymmetry. Motion of this nodal line could account for some of the observed propagating contrast, even in the absence of strong local deformation. The contribution of this mechanism depends on the scattering geometry and the distribution of scatterer velocities. Ensemble motion should therefore be accounted for without removing the propagating mechanical signals of interest. Dark ridges may thus arise from either insufficient Doppler shifts near a projected-velocity node or excessive spectral broadening in dynamically deforming tissue, with potentially complementary contributions. Local tissue rotation may therefore generate dark ridges even in the absence of appreciable strain, whereas deformation-induced spectral broadening involves relative motion between scatterers.

\par\medskip \noindent\textbf{Finite-bandwidth response and dynamic light scattering.} Controlled variations in sampling rate, exposure time, laser wavelength and scattering geometry, with consistent intensity scaling, could test the dependence of dark-fringe thickness and power loss on the spectral response. Local spectra across and on either side of a ridge, evaluated before display processing, would help distinguish attenuation, spectral asymmetry and low-frequency contributions. Varying the low-frequency rejection threshold and the effective high-frequency bandwidth independently could help distinguish these two contrast mechanisms. Independent displacement or strain-rate measurements are needed to determine whether the contrast can be calibrated against dynamic deformation.

\par\medskip \noindent\textbf{Mechanical perturbation by local tapping.} The localized dark fringe systematically observed at pencil-tip contact is consistent with sensitivity to mechanically induced local tissue deformation. Rapid local tissue motion and relative scatterer motion may generate Doppler shifts extending beyond the effective detection bandwidth, reducing detected spectral power. Contact may also alter local scattering and optical attenuation. Controlled mechanical excitation would help distinguish these contributions and establish their relationship to local deformation. The occurrence of similar dark contrast during spontaneous pattern propagation and localized mechanical excitation suggests that both phenomena may involve common optomechanical contrast mechanisms.

\par\medskip \noindent\textbf{Elastography perspectives.} Wave-based and contrast-based approaches could each be pursued with active or passive excitation. Active wave-based elastography would use controlled excitation to investigate mechanical wavelength, phase velocity, dispersion and attenuation, with layered models for inferring skin thickness and viscoelastic properties~\cite{Feng2022LayerSkin,Feng2023Wideband,Nguyen2011LayeredShear,Ma2024LayerMuscle,Ghaderi2026MultilayerSAW}. Passive wave-based elastography could exploit spatiotemporal correlations of naturally excited wave fields to recover propagation and dispersion information where the underlying assumptions are satisfied~\cite{Marmin2020PassiveHolography,Marmin2021NCiHolography}.

Active contrast-based elastography would investigate dark-fringe thickness and Doppler power loss in response to controlled mechanical perturbations, with independent measurements of motion and deformation. Passive contrast-based elastography would explore spontaneous pattern dynamics and morphology, including apparent velocity, thickness, curvature, orientation and lifetime, as candidate optomechanical biomarkers without requiring identification of individual wave modes. Both contrast-based approaches would require distinguishing tilt-induced contrast from deformation-induced spectral broadening and establishing sensitivity to tissue mechanics, reproducibility and robustness to excitation and instrumental conditions.

\needspace{4\baselineskip}\par\medskip \noindent\textsc{\bfseries Conclusion}\par\nobreak\vspace{0.5\baselineskip}

Ultrahigh-speed LDH reveals evolving dark wavefront-like contours on periocular skin in three volunteers, a few millimetres thick under the reported imaging conditions. Opposite Doppler spectral asymmetries across the fronts are compatible with Rayleigh-type surface motion or more complex mechanical contributions. Nodes of projected tissue velocity and local spectral broadening may both contribute to the observed dark contrast. The maximum visually estimated apparent pattern speed is approximately 5~m/s, distinct from a calibrated mechanical-wave velocity. The systematic localized fringe observed during pencil-tip tapping further supports sensitivity to mechanically induced perturbations. Beyond conventional wave-based elastography, these observations motivate the investigation of dark-fringe thickness and bandwidth-dependent Doppler power loss as potential optical observables of dynamic tissue deformation.

\needspace{4\baselineskip}\par\medskip \noindent\textsc{\bfseries Data and code availability}\par\nobreak\vspace{0.5\baselineskip}

Raw interferograms and associated media are available for Volunteers 1, 2 and 3 at \url{https://doi.org/10.5281/zenodo.24541389}, \url{https://doi.org/10.5281/zenodo.24504850} and \url{https://doi.org/10.5281/zenodo.24570418}, respectively, and for the tapping experiment in Volunteer 3 at \url{https://doi.org/10.5281/zenodo.24569985}. Acquisition and real-time rendering follow the companion skin-LDH study~\cite{Fischer2026SkinPreprint}, using Holovibes v14.14.1~\cite{Holovibes14141}; the color composites were rendered with HoloDoppler v1.6~\cite{HoloDoppler16}. The directional Doppler videos accompanying Figs.~\ref{fig:skin-saw}--\ref{fig:tapping} each span $\sim$ 4.0~s.

\bibliographystyle{apsrev4-2}
\bibliography{skinSAW}
\end{document}